\documentclass[11pt,a4paper]{article}
\usepackage[T1]{fontenc}
\usepackage{lmodern}
\usepackage{amsmath,amssymb,amsthm}
\usepackage[margin=30mm]{geometry}
\usepackage[hidelinks,linkcolor=blue,citecolor=magenta,colorlinks=true]{hyperref}
\usepackage[capitalise,nameinlink,noabbrev]{cleveref}
\newtheorem{theorem}{Theorem}
\newtheorem{lemma}[theorem]{Lemma}
\newcommand{\OPT}{\operatorname{OPT}}
\newcommand{\DFVS}{{\sc Directed Feedback Vertex Set}}
\allowdisplaybreaks[2]

\title{A deterministic $2$-approximation via linear programming for directed feedback vertex sets in tournaments}
\author{Ebrahim Ghorbani\thanks{Hamburg University of Technology, Institute for Algorithms and Complexity, Hamburg, Germany. \texttt{ebrahim.ghorbani@tuhh.de}.}
\and Matthias Mnich\thanks{Hamburg University of Technology, Institute for Algorithms and Complexity, Hamburg, Germany. \texttt{matthias.mnich@tuhh.de}.}}
\date{}
\begin{document}
\maketitle

\begin{abstract}
We give a deterministic $2$-approximation algorithm for the node-weighted \DFVS{} problem in tournaments, with run time $O(n^{701})$.

Our approach combines linear programming and dynamic programming. We derive new valid inequalities for variables indexed by nodes and pairs of nodes, using the analysis of the dynamic program of Ghorbani and Mnich (2026). The triangle graph of a tournament, introduced in our $9/4$-approximation (ICALP 2026), plays a crucial role in the rounding algorithm. We also obtain an LP relaxation of polynomial size whose optimum is at least half the weight of the returned directed feedback vertex~set.
\end{abstract}

\section{Introduction}
\label{sec:introduction}
A tournament is an orientation of a complete graph.
A directed feedback vertex set of a tournament $T$ is a set $F\subseteq V(T)$ such that $T-F$ is acyclic. In the node-weighted \DFVS{} problem, each node $v$ node has a non-negative rational weight~$w_v$, and the aim is to find a directed feedback vertex set of minimum weight. For $S\subseteq V(T)$, let $w(S)=\sum_{v\in S}w_v$. A tournament is acyclic if and only if it is transitive, or equivalently, if it contains no directed triangle. Thus the problem is equivalent to finding a transitive subtournament of maximum weight, or to hitting all directed triangles. We call a node set transitive if it induces a transitive subtournament.

Cai, Deng, and Zang~\cite{CDZ} gave a $5/2$-approximation for the problem. This was improved to $7/3$ by Mnich, Vassilevska Williams, and V\'egh~\cite{MVV}, and another $7/3$-approximation was given by Aprile, Drescher, Fiorini, and Huynh~\cite{ADFH}. Then recently we obtained~\cite{GM26a} a $9/4$-approximation. More recently, we gave~\cite{GM26b} a deterministic polynomial-time $(2+\varepsilon)$-approximation for tournaments for every fixed $\varepsilon>0$.

Lokshtanov, Misra, Mukherjee, Panolan, Philip, and Saurabh~\cite{LMMPPS} gave a randomized polynomial-time $2$-approximation, which can be derandomized at the cost of a quasipolynomial run time. They asked whether a deterministic $2$-approximation can be obtained in polynomial time. In this paper, we answer this question by combining linear programming and dynamic programming.

Throughout the paper, we use the random-access model with bit costs for arithmetic and addresses. Unless stated otherwise, run-time bounds suppress factors polynomial in the binary encoding length of the weights.

\begin{theorem}
\label{thm:main}
  There is a deterministic $2$-approximation algorithm for \DFVS{} in tournaments with non-negative rational node weights.
  For an $n$-node tournament, its run time is $O(n^{701})$.
\end{theorem}

Let $\OPT$ denote the minimum weight of a directed feedback vertex set. Our algorithm also constructs an LP relaxation of polynomial size whose optimum lies between $w(F)/2$ and $\OPT$, where $F$ is the returned set.

In independent work, Modak and Saurabh~\cite{MS26} also obtained a deterministic polynomial-time $2$-approximation.
For unweighted tournaments, their analysis gives a run-time
bound of $O(n^p(d+1))$ for the main recursive procedure,
where $d\le n$ and $p=5\cdot10^6$.
Our proof is independent of theirs and uses a different approach.  In comparison, our run-time bound of $O(n^{701})$ applies to weighted tournaments.

\subsection{Our methodology}

Linear programming has played an important role in approximation algorithms for \DFVS{} in tournaments. For a positive integer $k$, let $\mathcal T_{2k+1}$ denote the family of tournaments on $2k+1$ nodes whose minimum directed feedback vertex set has size at least $k$. A tournament is \emph{$\mathcal T_{2k+1}$-free} if it contains no subtournament belonging to this family.
The $7/3$-approximation of Mnich, Vassilevska Williams, and V\'egh~\cite{MVV} uses iterative rounding of an LP relaxation with inequalities requiring a directed feedback vertex set to contain at least one node of each directed triangle and at least three nodes of each $\mathcal T_7$-subtournament. Aprile, Drescher, Fiorini, and Huynh~\cite{ADFH} use one round of the Sherali--Adams hierarchy applied to the natural LP relaxation for hitting directed triangles. Both $7/3$-approximations first remove all $\mathcal T_7$-subtournaments by rounding LP solutions. In our $9/4$-approximation~\cite{GM26a}, the corresponding first step removes all $\mathcal T_9$-subtournaments. The approximation factors incurred in these removal steps prevent the resulting algorithms from attaining factor~2.

A central notion in our $9/4$-approximation is the \emph{triangle digraph} $H(T)$ of a tournament~$T$, which we introduced as our key tool~\cite{GM26a}. It consists of the nodes of $T$ and the arcs that belong to directed triangles of $T$. We call its underlying undirected graph the \emph{triangle graph}. We showed that this graph is perfect and used its structure to obtain the $9/4$-approximation. In our $(2+\varepsilon)$-approximation~\cite{GM26b}, we showed that its chromatic number is bounded on $\mathcal T_{2k+1}$-free tournaments for fixed $k$. A coloring of the triangle graph gives an exact dynamic program for these tournaments, which we combined with local ratio to obtain the $(2+\varepsilon)$-approximation. We then improved the run time by representing common in-neighborhoods of transitive sets using small subsets of nodes.

In the present paper, we combine linear programming and this dynamic program. As in the Sherali--Adams hierarchy, we use variables indexed by nodes and pairs of nodes, but use them to describe membership in a transitive set rather than in a directed feedback vertex set. The pairs constructed in the proof of the bound on the number of states give new valid inequalities: a transitive set can contain at most one pair from a family in which the union of any two pairs contains a directed cycle.

The triangle graph again plays a crucial role in this work, but in a different way: bounds on the weights of its neighborhoods allow us to control the LP values of pairs belonging to directed triangles. We generate the inequalities as needed in the ellipsoid method, rather than fixing a level of the Sherali--Adams hierarchy in advance.

\subsection{Proof overview}

\paragraph{Deterministic polynomial-time $2$-approximation.}
Let $y_v$ and $y_{uv}$ be the variables for nodes and pairs of distinct nodes, respectively. In an integral solution, $y_v$ indicates node membership and $y_{uv}$ indicates whether both nodes belong to a transitive set. For fractional values, write
\begin{equation*}
 h(y)=\sum_{v\in V(T)}w_vy_v
 \quad\text{and}\quad
 W=w(V(T)) \enspace .
\end{equation*}
The central step is to show that, given a fractional vector $y$, we can either find a transitive set $I$ with
\begin{equation*}
 w(I)\ge 2h(y)-W,
\end{equation*}
or find a violated valid inequality. In the first case, the complement of~$I$ has weight at most twice the fractional cost $W-h(y)$.

First, consider the problem of finding a maximum-weight transitive set by dynamic programming. Once some nodes have been chosen, we can extend the set by choosing a node that dominates all of them. The possible choices are therefore described by the intersection of the in-neighborhoods of the chosen nodes. If each such intersection encountered by the algorithm can be specified by a bounded number of nodes, there are only polynomially many distinct states. The key observation is that if the algorithm obtains a large set of chosen nodes such that removing any one of them changes the intersection, we can find many disjoint pairs of nodes with a special property: no transitive set can contain two of the pairs, and there is a node that cannot belong to a transitive set containing any one of the pairs. This gives a valid LP inequality stating that the sum of the variables of these pairs and of that node is at most one. If all but at most one of the pair variables are bounded below by a positive constant, a sufficiently large family of such pairs violates this inequality. This is how we turn a potential obstacle to the efficiency of the dynamic program into a means of finding a violated inequality.

The main difficulty is to find a sufficiently heavy subset of nodes on which we can apply this argument. We only need to consider nodes with $y_v>1/2$, because the other nodes do not contribute positively to the weight that must be retained in order to achieve factor~2. If the values of two node variables are sufficiently far above $1/2$, their pair variable is already bounded below by a positive constant. The same is true if only one of the two values is sufficiently far above $1/2$ and the other is above $1/2$. For the nodes whose values are close to $1/2$, we need a different argument.

The idea is to exploit the special families of pairs described above. Suppose we have found such a family, but now every node of a given set forms a directed triangle with each pair in the family. The larger the sum of the variables of the pairs in the family, the larger the lower bound on the pair variables within the given set that follows from our LP inequalities. We show how to enlarge the family while passing to a smaller set of nodes. For this, we consider an arc for which the set of nodes forming a directed triangle with its endpoints has maximum weight. The neighborhoods of this set in the triangle graph have bounded weight relative to the weight of the set itself. These bounds allow us either to select a sufficiently heavy subset directly or to reduce to smaller sets, compensating for the loss in weight by increasing the lower bound on the pair variables. The resulting recursive procedure selects a subset in which every pair belonging to a directed triangle has LP value at least a fixed positive constant.

The amount of weight that this procedure retains depends on how far the node variables are above $1/2$. By choosing a suitable threshold on these values, we show that half the weight selected from the nodes close to $1/2$ covers their entire contribution to the required weight of the transitive set. Together with the nodes whose variables are sufficiently far above $1/2$, the selected nodes form a subtournament on which the dynamic program either finds a maximum-weight transitive set in polynomial time or produces a violated inequality. If the weight of this transitive set is smaller than the fractional weight of the selected nodes, we obtain another violated inequality. Else, its complement in the original tournament is a directed feedback vertex set of weight at most twice the fractional cost.

Finally, we use the ellipsoid method to search for fractional solutions of cost less than half the weight of the best directed feedback vertex set found so far. At each step, we either obtain a violated valid inequality or improve the current directed feedback vertex set. A volume argument shows that, after polynomially many steps, the inequalities found by the algorithm, together with the integrality of the objective value after scaling the weights, certify the approximation guarantee. We also obtain an LP relaxation of polynomial size from these inequalities.

\paragraph{Improving the run time.}
The exponent in the run time of the dynamic program depends on the lower bound on the pair variables. To increase this lower bound, we refine the selection procedure. We order the nodes by the total weight of the nodes they dominate plus half their own weight, and consider arcs pointing backward in this order. We focus on a backward arc spanning an interval of maximum weight, which allows us to bound the weights of nearby intervals containing backward arcs. Using these bounds, we select an ordered sequence of disjoint node sets, with all arcs between sets pointing from earlier to later sets and the pair variables within each set bounded below. Every directed triangle in the union of the selected sets is then contained in a single set. This more refined analysis allows us to use the lower bound $1/1388$ on the relevant pair variables. Consequently, it suffices to represent the states of the dynamic program by at most $695$ nodes, giving the run-time bound $O(n^{697})$ per call. Accounting for the $O(n^4)$ ellipsoid iterations and the other computations gives the bound $O(n^{701})$.

\paragraph{Organization.}
The paper consists of two parts. In the first part (\crefrange{sec:inequalities}{sec:algorithm}), we establish a deterministic polynomial-time $2$-approximation. In \cref{sec:inequalities}, we introduce the variables and the valid inequalities, and in \cref{sec:exact}, we adapt our earlier dynamic program. We prove the main selection lemma in \cref{sec:selection} and use it in the rounding algorithm in \cref{sec:rounding}. In \cref{sec:algorithm}, we prove the deterministic polynomial-time $2$-approximation theorem.

The second part (\cref{sec:fast}) improves the run time to $O(n^{701})$.

\section{Variables and valid inequalities}\label{sec:inequalities}

Throughout, $T$ is the input tournament and $V=V(T)$. For a tournament $T'$, write $N_{T'}^+(v)$ and $N_{T'}^-(v)$ for the out- and in-neighborhoods of $v$; for an undirected graph $G$, write $N_G(v)$ for the neighborhood of $v$. The notation $T'[S]$ denotes the subtournament induced by $S$, and similarly for graphs. We omit subscripts when the tournament or graph is clear.

Put $d=n+\binom n2$. For a transitive set $I\subseteq V$, let $y^I\in\{0,1\}^d$ be given by
\begin{equation*}
 y_v^I=\mathbf 1[v\in I]\qquad\text{and}\qquad y_{uv}^I=\mathbf 1[\{u,v\}\subseteq I],
\end{equation*}
where $\mathbf 1[P]$ is the indicator of the statement $P$, and pairs are unordered and have distinct endpoints. Define
\begin{equation*}
 K=\operatorname{conv}\{y^I:I\subseteq V\text{ and }T[I]\text{ is transitive}\} \enspace .
\end{equation*}
With $h(y)=\sum_{v\in V}w_vy_v$, $W=w(V)$ and $\ell(y)=W-h(y)$, we have $\min_{y\in K}\ell(y)=\OPT$.

An inequality is \emph{valid} if it holds throughout $K$, and we call a violated valid inequality a \emph{cut}. We use variables for nodes and pairs, as in the Sherali--Adams hierarchy~\cite{SA90}. We do not need to optimize over $K$. Given a rational vector $y\in[0,1]^d$, we test the inequalities as we use them and return a cut if one is violated. Even when we work with a subset of~$V$, each inequality must be valid for the original tournament $T$.

\begin{lemma}\label{lem:triple}
For distinct nodes $u,v,x$, the inequality
\begin{equation}\label{eq:triple}
 y_{uv}+y_{ux}+y_{vx}\ge y_u+y_v+y_x-1
\end{equation}
is valid.
\end{lemma}

\begin{proof}
If $I$ contains $r$ of the three nodes, then $\binom r2\ge r-1$ for $0\le r\le3$.
\end{proof}

We can test \eqref{eq:triple} in polynomial time on all triples, not only directed triangles.

For an arc $u\to v$ in a tournament $T'$, define its \emph{completion set} as $C_{T'}(uv)=\linebreak N_{T'}^+(v)\cap N_{T'}^-(u)$.
Its nodes form directed triangles with $u,v$. For a pair $e=\{u,v\}$, let $C_{T'}(e)$ denote the same set, taking the orientation of its arc. Write $y_e=y_{uv}$.

Two distinct pairs are \emph{incompatible} if their union is not transitive. A family $\mathcal P$ of pairs is \emph{admissible for $S$} if its pairs have disjoint endpoints, are mutually incompatible, and $S\subseteq C_T(e)$ for every $e\in\mathcal P$. If $S\ne\emptyset$, the endpoints of $\mathcal P$ are therefore outside $S$. Write $p=\sum_{e\in\mathcal P}y_e$. The empty family is admissible for every set.

\begin{lemma}
\label{lem:admissible}
For every family $\mathcal P$ admissible for $S$, the following inequalities are valid:
\begin{align}
 p+y_v&\le1 &&\text{for }v\in S,\label{eq:anchor}\\
 \text{and}\qquad p+y_u+y_v-y_{uv}&\le1 &&\text{for distinct }u,v\in S.\label{eq:gain}
\end{align}
\end{lemma}
\begin{proof}
  A transitive set $I$ contains at most one pair of $\mathcal P$.
  If it contains such a pair, it contains no node of $S$.
  Otherwise $p=0$ at $y^I$, and both $y_v^I$ and $y_u^I+y_v^I-y_{uv}^I$ are at most one.
  This proves both inequalities.
\end{proof}

Taking the empty family in \eqref{eq:gain} gives
\begin{equation}
\label{eq:pair}
  y_{uv}\ge y_u+y_v-1 \enspace .
\end{equation}
We test \eqref{eq:triple} and~\eqref{eq:pair} at the start of rounding.

Put $s_v=2y_v-1$.

\begin{lemma}\label{lem:amplification}
Suppose $S$ is nonempty, $s_v\ge t>0$ for all $v\in S$, and $\mathcal P$ is admissible for $S$. If \eqref{eq:anchor} and~\eqref{eq:gain} hold at $y\in[0,1]^d$, then $z=t+p$ satisfies $0<z\le1$ and
\begin{equation}\label{eq:pair-lower}
 y_{uv}\ge p+\frac{s_u+s_v}{2}\ge z
 \qquad\text{for distinct }u,v\in S.
\end{equation}
Moreover, if $\mathcal M$ consists of $b$ pairs in $S$ and is admissible for a nonempty set $S'\subseteq S$, then $\mathcal P'=\mathcal P\cup\mathcal M$ is admissible for $S'$ and
\begin{equation}\label{eq:amplify}
 z'=t+\sum_{e\in\mathcal P'}y_e\ge(b+1)z \enspace .
\end{equation}
\end{lemma}

\begin{proof}
For $v\in S$, we have $t\le2y_v-1$ and $p\le1-y_v$. Hence $0<z\le1$, and \eqref{eq:gain} gives \eqref{eq:pair-lower}. The old and new pairs have disjoint endpoints, and the union of an old and a new pair contains a directed triangle formed by the old pair and one of the new endpoints. Both families are admissible for $S'$, so their union is also admissible. Each of the $b$ new pairs has value at least $z$ by \eqref{eq:pair-lower}. This gives \eqref{eq:amplify}.
\end{proof}

Every admissible family contains at most $n/2$ pairs. In each inequality, $p$ denotes the sum of the corresponding pair variables, rather than its value at the given vector $y$.

\section{The dynamic programming algorithm}\label{sec:exact}

We adapt our earlier dynamic program~\cite{GM26b}, whose states can be represented by common in-neighborhoods of transitive sets. Instead of bounding the number of states by excluding subtournaments, we use the pairs from the proof of that bound to obtain valid inequalities. For $R\subseteq S\subseteq V$, put
\begin{equation*}
 D_S(R)=\bigcap_{v\in R}N_{T[S]}^-(v)\qquad\text{with}\qquad D_S(\emptyset)=S \enspace .
\end{equation*}
We call $R$ a \emph{generator} of $U\subseteq S$ if $U=D_S(R)$; it is inclusion-minimal if no proper subset generates $U$. Let $M(U)$ be the maximum weight of a transitive subset of $U$. By considering the unique sink of a nonempty transitive set, we obtain
\begin{equation}\label{eq:dp}
 M(U)=\max\bigl(\{0\}\cup\{w_v+M(U\cap N_{T[S]}^-(v)):v\in U\}\bigr) \enspace .
\end{equation}

\begin{lemma}\label{lem:exact}
Let $S\subseteq V$ and let $k$ be a fixed positive integer. In time $O(n^{k+2})$, we can find
\begin{enumerate}
 \item either a maximum-weight transitive subset of $S$, or
 \item or some node $a\in S$ and a family of $k$ pairs in $S$ which are admissible for $\{a\}$.
\end{enumerate}
\end{lemma}

\begin{proof}
We evaluate \eqref{eq:dp} recursively, starting at $S=D_S(\emptyset)$. For each state $U$, we store its value and a transitive generator $R$ of size at most $k$. For $v\in U$, the set $R\cup\{v\}$ is a transitive generator of $U'=U\cap N_{T[S]}^-(v)$, since $v$ dominates $R$. Repeatedly delete a node from this generator if the deletion does not change $U'$. We obtain a transitive generator~$R'$ of size at most $k+1$. It is inclusion-minimal, since otherwise we could still delete a node.

If $|R'|\le k$, continue the evaluation, reusing the stored value if $U'$ has already been processed. Each transition decreases the size of the state, and unless a generator of size $k+1$ is found there are at most $\sum_{i=0}^k\binom{|S|}{i}$ distinct states. For the time bound, store each state by its $n$-bit incidence vector in a binary trie, with its generator, value and maximizing choice at the terminal node. A lookup or insertion takes $O(n)$ steps. There are at most $n$ transitions per state. Computing the new state and reducing its generator take $O(k^3n)$ elementary operations: each test of a deletion intersects at most $k+1$ in-neighborhoods, and at most $k+1$ deletion rounds are needed. As $k$ is fixed, the resulting bound is $O(n^{k+2})$ operations. Arithmetic on the stored weights (which are sums of input weights) and addressing costs contribute only a factor polynomial in the weight encoding length. By following the maximizing choices, we recover a transitive set of weight $M(S)$.

Suppose $|R'|=k+1$, and write $R'=\{a,r_1,\ldots,r_k\}$, where $a$ is the source of $T[R']$. By minimality, for each $i=1,\ldots,k$ there is a node
$
 u_i\in D_S(R'\setminus\{r_i\})\setminus D_S(R') \enspace .
$
It dominates $R'\setminus\{r_i\}$, and in particular $a$. It cannot belong to that set, since a node is not in its own in-neighborhood; nor can it equal $r_i$, since $a\to r_i$. Thus $u_i\notin R'$ and $r_i\to u_i$. The $u_i$ are distinct, since $u_i\to r_j$ for $i\ne j$, whereas $r_j\to u_j$. We have directed triangles $a\to r_i\to u_i\to a$ and, for $i\ne j$, directed cycles $r_i\to u_i\to r_j\to u_j\to r_i$. Hence the pairs $\{r_i,u_i\}$ are disjoint, mutually incompatible, and admissible for $\{a\}$. This is the second outcome.
\end{proof}

Note that we do not need to find a smallest generator of a state. Any inclusion-minimal generator of size $k+1$ gives the required family of pairs.

\section{Selection using the triangle graph}\label{sec:selection}

Put $\delta=10^{-30}$ and $q=10^8$. We seek a sufficiently heavy set $H$ such that
\begin{equation}\label{eq:triangle-pairs}
 y_{uv}\ge\delta
 \quad\text{for every pair $\{u,v\}$ in a directed triangle of $T[H]$ \enspace .}
\end{equation}
Every transitive set satisfies \eqref{eq:triangle-pairs}. The union of disjoint sets satisfying \eqref{eq:triangle-pairs} also satisfies it if no directed triangle meets more than one of the sets. We first prove two lemmas which do not involve $y$.

\subsection{Neighborhoods in the triangle graph}

Recall that the triangle graph $\Gamma$ of a tournament $T'$ is the underlying undirected graph of its triangle digraph $H(T')$; two nodes of $\Gamma$ are adjacent if they belong to a common directed triangle of $T'$. For a node set $U$, write $N_\Gamma[U]$ for $U$ and its neighbors, and $N_\Gamma^r[a]$ for the nodes at distance at most $r$ from $a$.

\begin{lemma}
\label{lem:weighted-degrees}
For every node set $Y$ it holds that
\begin{equation}\label{eq:weighted-average}
 \sum_{v\in Y}w_v\left(w(N_{T[Y]}^\pm(v))+\frac{w_v}{2}\right)
 =\frac{w(Y)^2}{2} \enspace .
\end{equation}
For an arc $u\to v$ in $T[S]$, write $C(u,v)=C_{T[S]}(uv)$, $M(u,v)=N_{T[S]}^+(u)\cap N_{T[S]}^-(v)$ and $d(v)=w(N_{T[S]}^+(v))+w_v/2$. Then
\begin{equation}\label{eq:score-difference}
 d(u)-d(v)=w(M(u,v))-w(C(u,v))+\frac{w_u+w_v}{2} \enspace .
\end{equation}
\end{lemma}

\begin{proof}
In \eqref{eq:weighted-average}, either sign can be used, since each arc contributes the product of its endpoint weights exactly once. To obtain \eqref{eq:score-difference}, compare the out-neighborhoods of $u$ and $v$.
\end{proof}

\begin{lemma}\label{lem:localization}
Suppose $T[S]$ has positive node weights and is not transitive. Let $L$ be the maximum weight of a completion set in $T[S]$ and $\Gamma$ its triangle graph. For every nonisolated node $a$ of $\Gamma$ and integer $r\ge1$,
$
 w(N_\Gamma^r[a])\le4(4r+1)L \enspace .
$
\end{lemma}

\begin{proof}
Use the notation $C(u,v)$, $M(u,v)$ and $d(v)$ from \cref{lem:weighted-degrees}.
If $uv$ is an edge of~$\Gamma$, choose $c\in C(u,v)$. A node $x\in M(u,v)$ belongs to $C(c,u)$ if $x\to c$ and to $C(v,c)$ otherwise. Moreover, $v\in C(c,u)$ and $u\in C(v,c)$ are outside $M(u,v)$. Consequently,
$
 w(M(u,v))+w_u+w_v\le w(C(c,u))+w(C(v,c))\le2L.
$
By \eqref{eq:score-difference} and $w(C(u,v))\le L$, we have $|d(u)-d(v)|\le2L$ along every edge of $\Gamma$.

For a set $X\subseteq S$ with at least two nodes, \eqref{eq:weighted-average} gives a node $u\in X$ with $w(A)+w_u/2\ge w(X)/2$, where $A=N_{T[X]}^-(u)$. As $w_u<w(X)$, the set $A$ is nonempty. Applying \eqref{eq:weighted-average} to out-neighborhoods in $T[A]$, choose $v\in A$ with $w(N_{T[A]}^+(v))+w_v/2\ge w(A)/2$. Since $N_{T[A]}^+(v)\subseteq M(v,u)$, from \eqref{eq:score-difference} we obtain that
\begin{equation*}
 \begin{aligned}
 d(v)-d(u)&\ge w(N_{T[A]}^+(v))+\frac{w_v+w_u}{2}-L\\
 &\ge\frac{w(A)+w_u}{2}-L\ge\frac{w(X)}4-L \enspace .
 \end{aligned}
\end{equation*}
Hence $w(X)\le4(L+\max_{x\in X}d(x)-\min_{x\in X}d(x))$. For $X=N_\Gamma^r[a]$, which has at least two nodes, the bound on $|d(u)-d(v)|$ for edges of $\Gamma$ gives $|d(x)-d(a)|\le2rL$ for every $x\in X$. Thus $\max_{x\in X}d(x)-\min_{x\in X}d(x)\le4rL$, proving the lemma.
\end{proof}

\begin{lemma}
\label{lem:neighborhoods}
Let $T[S]$ have positive node weights and let $a\to b$ be an arc whose completion set $C=C_{T[S]}(ab)$ has maximum weight $L>0$. For the triangle graph $\Gamma$ of $T[S]$, put
\begin{equation}\label{eq:neighborhoods}
 B=N_\Gamma[C]\qquad\text{and}\qquad O=N_\Gamma[B].
\end{equation}
Then $B$ contains $a,b$ and every node of a directed triangle meeting $C$, no directed triangle of $T[S]$ meets both $B$ and $S\setminus O$, and $w(O)\le52L$.
\end{lemma}

\begin{proof}
The first two assertions follow from the definition of the triangle graph. Since $C\subseteq N_\Gamma^1[a]$, we have $O\subseteq N_\Gamma^3[a]$. Thus \cref{lem:localization} gives $w(O)\le52L$.
\end{proof}

\subsection{A local separation lemma}

Let $J$ be a graph on a subset of the nodes of the tournament. We call its edges \emph{marked pairs}. Later, these will be pairs with small LP values.

\begin{lemma}\label{lem:local-separation}
Let $T[S]$ have positive node weights, let $a\to b$ be an arc with completion set $C=C_{T[S]}(ab)$ of weight $L>0$, and let $B\subseteq S$ contain $C$ and every node of a directed triangle meeting $C$. For a positive integer $q$, put $\varepsilon=1/(10000q)$. Suppose $J$ is a graph on~$B$ such that
\begin{align}
 w_v&\le\varepsilon L &&\text{for }v\in C,\label{eq:singleton-weight}\\
 w(N_J(v))&\le\varepsilon L &&\text{for }v\in B,\label{eq:marked-degree}\\
 \text{and}\qquad w(C_{T[S]}(uv)\cap C)&\le\varepsilon L
 &&\text{for unmarked arcs }u\to v\text{ in }T[B].\label{eq:unmarked-completion}
\end{align}
Then in deterministic polynomial time, we can find
\begin{enumerate}
 \item either a set $Z$ containing $a,b$ with $w(Z)<L/4$, such that no directed triangle in $T[S\setminus Z]$ meets both $C\setminus Z$ and $S\setminus(C\cup Z)$,
 \item or a family of $q$ pairs with endpoints in $B$, admissible for a set $H\subseteq C$ with $w(H)\ge L/160$.
\end{enumerate}
\end{lemma}

\begin{proof}
Write $C(u,v)=C_{T[S]}(uv)$ and $F_e=C_{T[S]}(e)\cap C$ for an arc $e$ or its underlying pair. All completion sets and neighborhoods below refer to the original sets $S$ and $C$.

\medskip
\noindent\textit{The matching}.
Consider the arcs $e$ with endpoints in $B$ and $w(F_e)\ge L/64$. All are marked by \eqref{eq:unmarked-completion}, including $a\to b$. Start with this arc and repeatedly choose another such arc whose endpoints are outside the $J$-neighborhoods of the endpoints already chosen. Stop after $128q$ choices or when no further choice is possible. The chosen pairs form an induced matching in $J$, since every chosen edge forbids its own endpoints and all their neighbors. If $D$ is the union of these forbidden neighborhoods, then $a,b\in D$ and, after $j$ choices, \eqref{eq:marked-degree} gives
\begin{equation}\label{eq:forbidden-weight}
 w(D)\le2j\varepsilon L \enspace .
\end{equation}

\medskip
\noindent\textit{Case} 1: The matching has fewer than $128q$ pairs.
Let $X$ consist of the nodes of $C\setminus D$ lying in directed triangles of $T[S\setminus D]$ that meet both $C$ and $S\setminus C$. We bound $w(X)$.

Every node of such a triangle belongs to $B$; its arcs have $w(F_e)<L/64$ by the stopping rule. If $x$ is one of its nodes outside $C$, then $x\ne a,b$ and at least one of $x\to b$ and $a\to x$ holds. In the first case $N_{T[S]}^-(x)\cap C\subseteq C(x,b)$, and in the second $N_{T[S]}^+(x)\cap C\subseteq C(a,x)$. As $x\notin D$, both pairs joining it to $a,b$ are unmarked. By \eqref{eq:unmarked-completion},
\begin{equation}\label{eq:outside-semidegree}
 \min\{w(N_{T[S]}^-(x)\cap C),w(N_{T[S]}^+(x)\cap C)\}\le\varepsilon L \enspace .
\end{equation}

The union of the completion sets of the three arcs of a directed triangle consists of the nodes of the triangle and all nodes which have both an in-neighbor and an out-neighbor in it. Indeed, any such node completes at least one of the three arcs. For each of the triangles under consideration, this union has weight less than $3L/64$ within $C$.

Fix a node $c$ of the triangle in $C$. If $w(N_{T[S]}^+(x)\cap C)\le\varepsilon L$, the out-neighbors of $c$ in $C$ that dominate $x$ belong to the union of the three completion sets, while the other out-neighbors have weight at most $\varepsilon L$. Hence $w(N_{T[C]}^+(c))\le(3/64+\varepsilon)L$. Reversing the orientations gives the analogous in-neighborhood bound if $w(N_{T[S]}^-(x)\cap C)\le\varepsilon L$. By \eqref{eq:outside-semidegree}, every node of $X$ satisfies at least one of the two bounds.

For either sign, let $Y$ consist of the nodes of $X$ satisfying the corresponding bound. By \eqref{eq:weighted-average} and~\eqref{eq:singleton-weight},
\begin{equation*}
 \frac{w(Y)^2}{2}\le (3/64+3\varepsilon/2)Lw(Y),
 \qquad\text{so}\qquad w(Y)\le(6/64+3\varepsilon)L \enspace .
\end{equation*}

Taking both signs gives $w(X)\le(12/64+6\varepsilon)L$. Thus for $Z=D\cup X$, \eqref{eq:forbidden-weight} yields
\begin{equation*}
 w(Z)\le\left(\frac3{16}+(256q+6)\varepsilon\right)L<\frac L4 \enspace .
\end{equation*}

By the definition of $X$, no directed triangle in $T[S\setminus Z]$ meets both $C\setminus Z$ and $S\setminus(C\cup Z)$. This gives the first outcome.

\medskip
\noindent\textit{Case} 2: The matching has $128q$ pairs.
For each chosen arc $e=u_e\to v_e$, let
\begin{equation*}
 \begin{gathered}
 A_e=N_{T[S]}^+(v_e)\cap C\qquad\text{and}\qquad
 B_e=N_{T[S]}^-(u_e)\cap C,\\
 \text{with}\qquad F_e=A_e\cap B_e \enspace .
 \end{gathered}
\end{equation*}
For an arc $x\to x'$,
\begin{equation*}
 (N_{T[S]}^+(x')\setminus N_{T[S]}^+(x))\cap C
 =C(x,x')\cap C
 =(N_{T[S]}^-(x)\setminus N_{T[S]}^-(x'))\cap C \enspace .
\end{equation*}

Since endpoints of distinct matched pairs are nonadjacent in $J$, \eqref{eq:unmarked-completion} implies that, for distinct chosen pairs $e,f$, at least one of the two differences between $A_e,A_f$ has weight at most $\varepsilon L$. The same holds for $B_e,B_f$.

Divide $[0,L]$ into $128$ subintervals of length $L/128$, assigning each boundary point to one subinterval. By the pigeonhole principle, there is a family $\mathcal M$ of $q$ chosen pairs with $w(A_e)$ in the same subinterval. Let $A_*$ and $B_*$ be minimum-weight members of the respective families of sets indexed by $\mathcal M$. By the preceding bound and the choice of $A_*,B_*$,
\begin{equation}
\label{eq:minimum-differences}
 \begin{gathered}
 w(A_*\setminus A_e)\le\varepsilon L\qquad\text{and}\qquad
 w(B_*\setminus B_e)\le\varepsilon L\\
 \text{for every }e\in\mathcal M,
 \end{gathered}
\end{equation}
because the difference from a smaller-weight set to a larger-weight set cannot have greater weight than the reverse difference.

Choose $f\in\mathcal M$ with $B_f=B_*$. The subinterval bound gives
\begin{equation*}
 w(A_f\setminus A_*)=w(A_f)-w(A_*)+w(A_*\setminus A_f)
 \le L/128+\varepsilon L \enspace .
\end{equation*}

As $w(F_f)\ge L/64$ and $F_f=A_f\cap B_*$, we have $w(A_*\cap B_*)\ge L/128-\varepsilon L$. Hence, for $H=\bigcap_{e\in\mathcal M}F_e$, \eqref{eq:minimum-differences} gives
\begin{equation*}
 \begin{aligned}
 w(H)&\ge w(A_*\cap B_*)-\sum_{e\in\mathcal M}
 \bigl(w(A_*\setminus A_e)+w(B_*\setminus B_e)\bigr)\\
 &\ge\left(\frac1{128}-(2q+1)\varepsilon\right)L
 \ge\frac L{160} \enspace .
 \end{aligned}
\end{equation*}

For distinct $e,f\in\mathcal M$, if $u_e\to v_f$, then $H\subseteq C(u_e,v_f)$, contrary to \eqref{eq:unmarked-completion}, since the cross pair is unmarked and $w(H)>\varepsilon L$. Thus $v_f\to u_e$, and similarly $v_e\to u_f$. The cycle $u_e\to v_e\to u_f\to v_f\to u_e$ shows that the pairs are incompatible. As they also have disjoint endpoints and all complete directed triangles with every node of $H$, the family is admissible for $H$.

Each step takes polynomial time: the matching needs at most $|S|/2$ choices among pairs, $X$ is found by enumerating triangles, and subinterval assignment and intersections use rational weight comparisons and set operations. Choices can be made in any fixed order.
\end{proof}

\subsection{Selection of the node set}

\begin{lemma}
\label{lem:select}
  Let $y\in[0,1]^d$ be rational and satisfy \eqref{eq:triple}.
  Suppose $S$ consists of positive-weight nodes with $s_v\ge t>0$, where $t$ is rational, and $\mathcal P$ is admissible for $S$. Put $z=t+\sum_{e\in\mathcal P}y_e$.
  In polynomial time in the input encoding lengths, we can return a cut or a subset $H\subseteq S$ satisfying \eqref{eq:triangle-pairs} with $w(H)\ge\sqrt z\,w(S)$.
\end{lemma}
\begin{proof}
  We proceed by induction on $|S|$, giving a recursive algorithm with $y$ and $t$ fixed.
  If any call returns a cut, we stop. We break ties by a fixed order of the nodes.

If $S=\emptyset$, return $\emptyset$.
Otherwise test \eqref{eq:anchor} and~\eqref{eq:gain} for $\mathcal P$ on $S$, so that $0<z\le1$ and \eqref{eq:pair-lower} holds.
If $z\ge\delta$ or $T[S]$ is transitive, return $S$, which satisfies \eqref{eq:triangle-pairs} and the weight bound. Henceforth, $z<\delta$ and $T[S]$ is not transitive.

  Choose a maximum-weight completion set $C=C_{T[S]}(ab)$ with $L=w(C)$ and take $B,O$ as in \eqref{eq:neighborhoods}, for the triangle graph of $T[S]$.
  On $B$, let $J$ have edges $\{u,v\}$ with $y_{uv}<1/6$. Put $\mu=52\sqrt z$.
  Consider the following candidate sets:
\begin{enumerate}
 \item the singletons in $C$;
 \item the sets $N_J(v)$ for $v\in B$;
 \item the sets $C_{T[S]}(uv)\cap C$ for unmarked pairs $\{u,v\}\subseteq B$.
\end{enumerate}
In the third type, $uv$ is taken in its tournament orientation. All candidates satisfy \eqref{eq:triangle-pairs}, unless we find a cut. This is immediate for singletons. For distinct $x,x'\in N_J(v)$, \eqref{eq:triple} and $y_v,y_x,y_{x'}>1/2$ give
\begin{equation*}
 y_{xx'}\ge y_v+y_x+y_{x'}-1-y_{vx}-y_{vx'}>1/6 \enspace .
\end{equation*}

For a candidate of the third type, test \eqref{eq:gain} with the admissible family consisting of $\{u,v\}$. For any pair $xx'$ of the candidate, it gives $y_{xx'}\ge y_{uv}+y_x+y_{x'}-1>1/6$.

If a candidate $H$ has weight at least $\mu L$, recurse on $S\setminus O$ with the original family, obtaining a set of weight at least $\sqrt z\,w(S\setminus O)$. Its union with $H$ satisfies \eqref{eq:triangle-pairs}, since no directed triangle meets both $B$ and $S\setminus O$. The weight bound follows from \linebreak $w(H)\ge52\sqrt z L\ge\sqrt z\,w(O)$.

Otherwise all candidates have weight less than $\mu L$. Since $\mu<52\cdot10^{-15}<1/(10000q)$, the bounds on the weights of the three types of sets give \eqref{eq:singleton-weight}, \eqref{eq:marked-degree}, and \eqref{eq:unmarked-completion}. Apply \cref{lem:local-separation}. We distinguish its two outcomes.

\medskip
\noindent\textit{Case} 1: The lemma returns $Z$. Put $H=C\setminus Z$ and $R=S\setminus(C\cup Z)$. Recurse on $H$ with $\mathcal P\cup\{\{a,b\}\}$ and on $R$ with $\mathcal P$. By \eqref{eq:amplify}, the enlarged family is admissible and its parameter is at least $2z$. No triangle meets both recursive sets, so the union of their outputs satisfies~\eqref{eq:triangle-pairs}. Its weight is at least
\begin{equation*}
 \begin{aligned}
 \sqrt{2z}\,w(H)+\sqrt z\,w(R)
 &=\sqrt z\bigl(w(S)-w(Z)+(\sqrt2-1)w(H)\bigr)
 \ge\sqrt z\,w(S),
 \end{aligned}
\end{equation*}

since $w(Z)<L/4$, $w(H)>3L/4$ and $3(\sqrt2-1)>1$.

\medskip
\noindent\textit{Case} 2: The lemma returns a family $\mathcal M$ of $q$ pairs admissible for $H\subseteq C$, with\linebreak \mbox{$w(H)\ge L/160$}. Recurse on $H$ with $\mathcal P\cup\mathcal M$ and on $S\setminus O$ with $\mathcal P$. By \eqref{eq:amplify}, the enlarged family is admissible and its parameter is at least $(q+1)z$. Thus the first call returns a set of weight at least
\begin{equation}
 \sqrt{qz}\,w(H)\ge\frac{\sqrt q}{160}\sqrt z\,L
 \ge52\sqrt z\,L\ge\sqrt z\,w(O) \enspace .
\end{equation}

The other call gives weight at least $\sqrt z\,w(S\setminus O)$. Since $H\subseteq B$, no directed triangle meets both recursive sets; the union of their outputs satisfies \eqref{eq:triangle-pairs} and the required weight bound.

This proves correctness by induction, since the recursive sets are disjoint proper subsets of $S$. In every nonempty call, at least one node is not passed to any child: all of $O$ is omitted in the candidate case, and $a,b$ in Cases 1 and 2. Terminal calls have no children. Associate each nonempty call with one such node. No two calls are associated with the same node, since the sets passed to further calls are disjoint and do not contain the associated node. Thus there are at most $n$ nonempty calls. Empty calls may be omitted. Each call uses polynomially many rational operations and inequality tests. The families have at most $n/2$ pairs, and the parameters are sums of the input rational coordinates and $t$. All numbers have polynomial encoding length; comparisons with $\sqrt z$ are made by squaring non-negative quantities.
\end{proof}

\section{Rounding}\label{sec:rounding}

\begin{lemma}\label{lem:rounding}
Given non-negative rational weights and a rational vector $y\in[0,1]^d$, a deterministic algorithm either returns a transitive set $I\subseteq V$ with
\begin{equation}\label{eq:round-target}
 w(I)\ge2h(y)-W,
\end{equation}
or returns a cut. Its run time is $O(n^{k+2})$, where $k=5\cdot10^{29}+1$, times a polynomial in the encoding lengths of the weights and $y$. For integer weights, every cut has integer coefficients of absolute value at most $\max\{1,W\}$ and an integer right-hand side.
\end{lemma}

\begin{proof}
Test \eqref{eq:triple} and~\eqref{eq:pair}. Put $U=\{v\in V:w_v>0,\ s_v>0\}$. Then
\begin{equation}\label{eq:surplus}
 2h(y)-W=\sum_{v\in V}w_vs_v\le\sum_{v\in U}w_vs_v \enspace .
\end{equation}
Partition $U$ into $E=\{v\in U:s_v\ge2\delta\}$ and $L_0=\{v\in U:0<s_v<2\delta\}$. We first find a subset $H\subseteq L_0$ satisfying \eqref{eq:triangle-pairs} and
\begin{equation}\label{eq:low-weight}
 \frac{w(H)}2\ge\sum_{v\in L_0}w_vs_v \enspace .
\end{equation}

If $L_0=\emptyset$, take $H=\emptyset$. Otherwise, for $r>0$ put $L_r=\{v\in L_0:s_v\ge r\}$ and let $A=\max_r\sqrt r\,w(L_r)$. It suffices to maximize over the values $s_v$ for $v\in L_0$, since increasing~$r$ to the smallest $s_v$ of a nonempty $L_r$ does not change $L_r$. We have
\begin{equation*}
 \sum_{v\in L_0}w_vs_v=\int_0^{2\delta}w(L_r)\,dr
 \le A\int_0^{2\delta}\frac{dr}{\sqrt r}
 =2A\sqrt{2\delta}<\frac A2 \enspace .
\end{equation*}

Applying \cref{lem:select} to the maximizing $L_r$, with $t=r$ and $\mathcal P=\emptyset$, gives the required~$H$ of weight at least $A$, or a cut.

Set $S=E\cup H$. By \eqref{eq:pair}, a pair $uv$ in $S$ meeting $E$ has value at least $(s_u+s_v)/2>\delta$. Consequently two disjoint pairs with values below $\delta$ must both lie in $H$. Their union is transitive: any directed triangle in the union would contain both nodes of one of the pairs, contradicting \eqref{eq:triangle-pairs}. Thus every mutually incompatible family of disjoint pairs in $S$ contains at most one pair with value below $\delta$.

Apply \cref{lem:exact} with $k=1/(2\delta)+1=5\cdot10^{29}+1$. If it returns a family $\mathcal Q$ of $k$ pairs admissible for $\{a\}$, then
\begin{equation*}
 \sum_{e\in\mathcal Q}y_e+y_a
 \ge(k-1)\delta+y_a>1,
\end{equation*}
because $a\in U$. Return the corresponding cut \eqref{eq:anchor}. Otherwise, the dynamic program finds a maximum-weight transitive subset $I$ of $S$. Test the inequality $\sum_{v\in S}w_vy_v\le w(I)$, which is valid because every transitive set restricts to a transitive subset of $S$. If it holds, then
\begin{equation*}
 \begin{aligned}
 w(I)&\ge\sum_{v\in E}w_vy_v+\sum_{v\in H}w_vy_v\\
 &\ge\sum_{v\in E}w_vs_v+\frac{w(H)}2
 \ge\sum_{v\in U}w_vs_v\ge2h(y)-W,
 \end{aligned}
\end{equation*}
using $y_v\ge s_v$, $y_v>1/2$ on $H$, and \eqref{eq:low-weight} and~\eqref{eq:surplus}.

All steps except the single exact dynamic program take polynomial time. The triple and admissible-family inequalities have coefficients in $\{-1,0,1\}$, since the pairs of each family are distinct and their endpoints lie outside its tested set. In the final weighted inequality, the coefficients are the node weights, bounded by $W$. All right-hand sides are integral for integer weights. This proves the run-time and coefficient bounds.
\end{proof}

\section{The approximation algorithm}\label{sec:algorithm}

We use the rounding algorithm of \cref{lem:rounding} in the ellipsoid method. The proof below applies to any rounding algorithm with the same two outcomes and coefficient bounds. First multiply the rational weights by a common denominator to make them integral. The product of their denominators has polynomial encoding length, and scaling does not change the approximation ratio. We use $w,W,\ell$ for the scaled quantities. If $W=0$ or $n\le1$, return a feedback vertex set of weight zero ($V$ if $W=0$, and $\emptyset$ otherwise), with the coordinate box as the LP relaxation. Henceforth, $W\ge1$ and $d\ge2$.

For a query $y\in[0,1]^d$, \cref{lem:rounding} either gives a cut or a transitive set satisfying \eqref{eq:round-target}, whose complement $F$ has
\begin{equation}\label{eq:cost}
 w(F)\le W-(2h(y)-W)=2\ell(y) \enspace .
\end{equation}

Let $\Delta$ be the simplex with vertices $y^\emptyset$, all $y^{\{v\}}$, and all $y^{\{u,v\}}$. It is contained in $K$, since sets of size at most two are transitive. List the node coordinates and singleton columns first, and then the pair coordinates and pair columns. The matrix with the $d$ nonzero vertices of $\Delta$ as columns is block upper triangular with identity diagonal blocks. Its determinant is one, so $\operatorname{vol}(\Delta)=1/d!$. Put
\begin{equation*}
 \eta=\frac14,\qquad\lambda=\frac{\eta}{W+1}\qquad\text{and}\qquad
 \nu=\frac{\lambda^d}{2d!} \enspace .
\end{equation*}

\clearpage
\pagebreak
We use the rational central-cut updates of the ellipsoid method~\cite[Section~3.2]{GLS}. In dimension $d\ge2$, starting from a ball of integer radius $R\ge1$, the update at a rational center $y$ with a nonzero integer normal $a$ contains the intersection of the current ellipsoid with $a^{\mathsf T}(x-y)\le0$ and reduces its volume by a factor at most $\exp(-1/(4d))$. With normals of bounded binary encoding length, these updates take polynomial time and maintain polynomial encoding length in the dimension, the number of updates, and the encoding lengths of the radius and normals. Thus,
\begin{equation}
\label{eq:iteration-count}
 N=4d\left\lceil\log_2\frac{(2R)^d}{\nu}\right\rceil
\end{equation}
updates suffice for volume at most $\nu$; the initial volume is at most $(2R)^d$. For the explicit run time, we give the quantitative bounds for these updates in \cref{lem:central-cuts}. We use only the containment and volume bounds for these updates. We do not need a separation algorithm for a fixed polytope.

Start with the ball of radius $R=d$ about the origin, which contains the coordinate box. Initially take $F=V$ and $C=w(F)=W$. We store the best directed feedback vertex set found so far and its weight $C$. At each center $y$, perform one of the following steps:
\begin{enumerate}
 \item If a coordinate bound is violated, take its central cut.
 \item Otherwise, if $\ell(y)>C/2-\eta$, take the central cut of $\ell(x)\le C/2-\eta$.
 \item Otherwise, apply \cref{lem:rounding}. If it returns a cut, record the valid inequality and take its central cut. If it returns a transitive set with complement $F'$, then by \eqref{eq:cost}, its cost satisfies $C'=w(F')\le2\ell(y)\le C-2\eta<C$. Replace $F,C$ by $F',C'$. If $C=0$, return $F$ and the coordinate box; otherwise take the central cut of the tightened inequality $\ell(x)\le C/2-\eta$, which is violated since $C\le2\ell(y)$.
\end{enumerate}
Here the central cut of a violated inequality $a^{\mathsf T}x\le\beta$ is $a^{\mathsf T}(x-y)\le0$, which contains the halfspace of the original inequality. All normals are nonzero: a constant valid inequality cannot be violated, and $\ell$ is nonconstant since $W>0$.

Unless the algorithm terminates with cost zero, each step performs one update.
After~$N$ updates let $F$ and $C$ denote the final stored set and cost, and let $P$ be the coordinate box intersected with the halfspaces of the recorded valid inequalities, excluding the objective bounds.

\begin{lemma}\label{lem:final-ellipsoid}
We have $K\subseteq P$, and the set
\begin{equation*}
 P\cap\{x:\ell(x)\le C/2-\eta\}
\end{equation*}
is contained in the final ellipsoid, whose volume is at most $\nu$.
\end{lemma}

\begin{proof}
All recorded inequalities are valid. Since the stored cost is nonincreasing, every point of the displayed set satisfies all the original inequalities used for central cuts, including the earlier objective bounds. The containment property of the updates gives the assertion.
\end{proof}

\begin{theorem}\label{thm:polynomial}
There is a deterministic polynomial-time $2$-approximation algorithm for \DFVS{} in tournaments with non-negative rational node weights. The algorithm also constructs an LP relaxation of polynomial size whose optimum is at least half the weight of the returned directed feedback vertex set.
\end{theorem}

\begin{proof}
The algorithm above returns a directed feedback vertex set. The assertion holds if its weight is zero. Otherwise, let $\alpha=\min_{y\in P}\ell(y)$. By \cref{lem:final-ellipsoid}, $K\subseteq P$ and the final ellipsoid has volume at most $\nu$. If $\alpha\le C/2-2\eta$, take a minimizer $y^*$. By convexity and $\Delta\subseteq P$, the simplex $(1-\lambda)y^*+\lambda\Delta$ is contained in $P$. Since $0\le\ell\le W$ on the box, for every $s\in\Delta$ we have
\begin{equation*}
 \ell((1-\lambda)y^*+\lambda s)\le\alpha+\lambda W<C/2-\eta \enspace .
\end{equation*}

Hence the simplex belongs to the final ellipsoid, although its volume is $\lambda^d/d!=2\nu$, a contradiction. Thus $\alpha>(C-1)/2$. The scaled objective is integral on every $y^I$, and $C$ is an integer. It follows that $2\lceil\alpha\rceil>C-1$ and hence
\begin{equation*}
 \OPT\ge\lceil\alpha\rceil\ge C/2=w(F)/2 \enspace .
\end{equation*}

To obtain the LP lower bound, write $P=\{y:Ay\le b\}$ and $h(y)=c^{\mathsf T}y$. Solve the explicit rational LP maximizing $c^{\mathsf T}y$ over $P$ and obtain an optimal dual vector $\pi\ge0$ with $A^{\mathsf T}\pi=c$ and $b^{\mathsf T}\pi=W-\alpha$ (the variables are unrestricted apart from the rows of $Ay\le b$). Combining the rows with multipliers $\pi$ yields $c^{\mathsf T}y\le W-\alpha$. Because $c$ is integral, rounding down the right-hand side gives the valid inequality $c^{\mathsf T}y\le W-\lceil\alpha\rceil$, or $\ell(y)\ge\lceil\alpha\rceil$. Add this inequality to $P$, obtaining $P'$. The dual vector certifies the derivation of the new row. As $K\subseteq P'$,
\begin{equation}\label{eq:certificate}
 \frac{w(F)}2\le\min_{y\in P'}\ell(y)\le\OPT\le w(F) \enspace .
\end{equation}
We solve this last LP only to obtain the certificate; the approximation algorithm does not need this step.

For the chosen $\nu$ and $R=d$, \eqref{eq:iteration-count} gives $N=O(d^2(\log d+\log(W+1)))$. The normals have integer coefficients of absolute value at most $W$, and all recorded right-hand sides have polynomial encoding length. The rational central-cut updates and the rounding algorithm of \cref{lem:rounding} therefore take polynomial time. The relaxation consists of the box, at most~$N$ recorded rows, and at most one objective-rounding row. The last LP and its dual have polynomial encoding length and can be solved in polynomial time. Dividing the scaled weights and objective by the common denominator preserves \eqref{eq:certificate} for the original weights.
\end{proof}

This completes the proof of the first part of \cref{thm:main}. In the next section, we improve the run time of the algorithm to the one claimed in the second part of \cref{thm:main}.

\section{Improving the run time}
\label{sec:fast}
The run time of the algorithm is dominated by the dynamic program, where the exponent depends on $1/(2\delta)+1$. In this section, we use a larger value of $\delta$ to improve the run time. We change only the selection procedure and its application in the rounding algorithm. The valid inequalities, the dynamic program, and the ellipsoid algorithm remain the same.

Throughout this section, put $\delta=1/1388$ and $q=32$. For a given vector $y$, we call a nonempty node set $H$ a \emph{block} if $y_{uv}\ge\delta$ for every two distinct nodes $u,v\in H$. A sequence of disjoint blocks $H_1,\ldots,H_m$ is \emph{ordered} if, whenever $i<j$, every node of $H_i$ dominates every node of $H_j$. We also allow the empty sequence. A block need not be transitive, and the union of an ordered sequence of blocks need not be transitive.

To bound the total weight of the blocks, put $g_j=1$ for all negative integers $j$, and, for $j\ge0$, define
\begin{equation}
\label{eq:fast-recurrence}
 g_j=
 \begin{cases}
  3g_{j-1}+26,&\text{if }0\le j<5,\\
  g_{j-1}+1696+5g_{j-5},&\text{if }j\ge5 \enspace .
 \end{cases}
\end{equation}
For $z>0$, set
\begin{equation}
\label{eq:fast-function}
 f(z)=
 \begin{cases}
  1,&\text{if }z\ge\delta,\\
  1/g_j,&\text{if }\delta/2^{j+1}\le z<\delta/2^j\text{ for }j\ge0 \enspace .
 \end{cases}
\end{equation}
We refer to the index $j$ in the second case as the level of $z$. The sequence $(g_j)_{j\ge0}$ is strictly increasing, and hence $f$ is nondecreasing. In particular, if $z$ has level $j$, then
\begin{equation}
\label{eq:fast-level-shifts}
 f(2z)\ge\frac1{g_{j-1}}
 \qquad\text{and}\qquad
 f(qz)\ge\frac1{g_{j-5}},
\end{equation}
including the cases in which the indices on the right are negative. We will also use
\begin{equation*}
 1696=52q+32 \enspace .
\end{equation*}

We first establish some properties of the order by weighted outdegrees.

\subsection{Backward arcs and intervals}\label{subsec:fast-geometry}

In this subsection, let $S$ be any nonempty set of positive-weight nodes. Order the nodes of $S$ by nonincreasing values of the adjusted weighted outdegree
\begin{equation*}
 d_S(v)=w(N_{T[S]}^+(v))+\frac{w_v}{2} \enspace .
\end{equation*}

Break ties using a fixed order of the input nodes. All intervals considered below are intervals of this linear order. Write $u<v$ if $u$ precedes $v$ in this order.

Let $B$ be the undirected graph on $S$ in which $uv$ is an edge if $u<v$ and $v\to u$ in $T$, or vice versa. Thus an edge of $B$ corresponds to a backward arc of the ordered tournament. For $X\subseteq S$, let $N_B(X)=\bigcup_{v\in X}N_B(v)$. We write $N_B^-(v)$ and $N_B^+(v)$ for the earlier and later neighbors of $v$ in $B$, respectively; these superscripts refer to the order, not to the orientation of the arc of $T$.

Suppose that $B$ has an edge. Among all edges of $B$, choose one whose endpoints span an interval of maximum weight, including both endpoints. Let $u_0<v_0$ be its endpoints, and let $J_0$ be this interval. Write $L=w(J_0)>0$. Let $J_1$ be the smallest interval containing $J_0\cup N_B(J_0)$.

Represent each node $v$ by an interval $[a_v,b_v]$ of length $w_v$. Arrange these intervals consecutively in the chosen order so that $J_0$ corresponds to $[0,L]$. The algorithm only needs the endpoints, which are sums of rational weights. For every edge $xy$ of $B$ with $x<y$ it holds
\begin{equation}
\label{eq:fast-span}
 b_y-a_x\le L \enspace .
\end{equation}
Consequently, all intervals of nodes in $J_1$ lie in $[-L,2L]$, and each node of $J_1$ has weight at most $L$. For the latter assertion, every node of $J_0$ has weight at most $L$. If $J_1$ extends beyond either endpoint of $J_0$, the additional nodes on that side belong to an interval spanned by an edge of $B$ with one endpoint in $J_0$ and the other at the corresponding endpoint of $J_1$. Such an interval has weight at most $L$.

There is no edge of $B$ with one endpoint strictly before $J_0$ and the other strictly after~$J_0$, since the interval of such an edge would have weight greater than $L$. This uses the positivity of all weights in $S$.

For a nonempty set $H\subseteq S$, let $K(H)$ be the smallest interval containing \mbox{$J_0\cup H\cup N_B(H)$}. Suppose we find an ordered sequence of blocks with union $H$ such that
\begin{equation}
\label{eq:fast-payment}
 w(H)\ge f(z)w(K(H)) \enspace .
\end{equation}
Let $S^-$ and $S^+$ be the nodes strictly before and strictly after $K(H)$, respectively. All arcs between $S^-$ and $H$, between $H$ and $S^+$, and between $S^-$ and $S^+$ point in the indicated order. Indeed, the first two assertions follow from the definition of $K(H)$, and the third follows from the absence of a backward edge spanning all of $J_0$. In the inductive proof below, we recursively select ordered blocks in $S^-$ and $S^+$ using the original $t$ and $\mathcal P$, which remain admissible there. If neither call returns a cut, we concatenate their sequences with the sequence on $H$, obtaining total weight at least
\begin{equation}
 f(z)w(S^-)+w(H)+f(z)w(S^+)\ge f(z)w(S) \enspace .
\end{equation}

In each use of this construction, $H\ne\emptyset$, so both exterior sets are proper subsets of $S$.

\begin{lemma}
\label{lem:fast-interval-bounds}
The following bounds hold for $K(H)$:
\begin{enumerate}
 \item If $H=\{v\}$ for some $v\in J_1$, then $w(K(H))\le3L$.
 \item If $v\in J_1$ and $H$ is a nonempty subset of either $N_B^-(v)\cap J_1$ or $N_B^+(v)\cap J_1$, then $w(K(H))\le3L$.
 \item If $x<v$ are adjacent in $B[J_1]$ and $H$ is a nonempty subset of $C_{T[S]}(vx)$, then $w(K(H))\le5L$.
 \item If $H\subseteq J_0$ is nonempty, then $w(K(H))\le3L$. If $H\subseteq J$ for a nonempty prefix or suffix $J$ of $J_0$, then $w(K(H))\le2L+w(J)$.
\end{enumerate}
\end{lemma}

\begin{proof}
A backward neighbor of a node $v$ lying before $v$ has left endpoint at least $b_v-L$, and one lying after $v$ has right endpoint at most $a_v+L$, by \eqref{eq:fast-span}.

For (i), since $w_v\le L$, the intervals of $v$ and its backward neighbors are all contained in $[b_v-L,a_v+L]$. If $v$ lies in $J_0$, this interval contains $[0,L]$ and has length at most $2L$. If $v$ lies strictly before $J_0$, then $b_v\ge-L$ and $a_v+L\le L$. Thus the interval containing both $[b_v-L,a_v+L]$ and $[0,L]$ has length at most $3L$. The case in which $v$ lies after $J_0$ follows by reversing the order.

For (ii), suppose first that $H\subseteq N_B^-(v)\cap J_1$. Every interval of a node $x\in H$ lies in $[\max\{-L,b_v-L\},a_v]$. It follows from \eqref{eq:fast-span} that $H$ and all its backward neighbors lie within
\begin{equation*}
 [\max\{-2L,b_v-2L\},a_v+L] \enspace .
\end{equation*}

If $a_v<0$, the interval containing this interval and $[0,L]$ is contained in $[-2L,L]$. If $a_v\ge0$, we have $b_v\le2L$, and $[b_v-2L,a_v+L]$ contains $[0,L]$ and has length $3L-w_v\le3L$. The bound for later neighbors follows by reversing the order.

For (iii), a node completing the arc $vx$ that lies before $x$ is a backward neighbor of $x$, and one that lies after $v$ is a backward neighbor of $v$. Since $w_x,w_v\le L$, every node of $C_{T[S]}(vx)$ therefore lies within $[b_x-L,a_v+L]$. Applying \eqref{eq:fast-span} once more to its backward neighbors gives the interval $[b_x-2L,a_v+2L]$. This contains $[0,L]$ since $x,v\in J_1$. Its length is $4L+a_v-b_x\le5L$, again by \eqref{eq:fast-span} for $xv$.

For (iv), if $H\subseteq J_0$ then $H$ and its backward neighbors lie in $[-L,2L]$. If $H$ lies in a prefix $J$ of $J_0$, they lie in $[-L,w(J)+L]$, which also contains $[0,L]$. This gives the sharper bound, and reversing the order gives the corresponding bound for a suffix.
\end{proof}

The score order is used in the next lemma.

\begin{lemma}\label{lem:fast-score-completion}
Let $v\in S$ and let $X$ be a nonempty subset of either $N_B^-(v)$ or $N_B^+(v)$. There is a node $x\in X$ such that
\begin{equation*}
 w(C_{T[S]}(\{v,x\}))\ge\frac{w(X)}2 \enspace .
\end{equation*}

Such a node can be found in polynomial time.
\end{lemma}

\begin{proof}
For any backward arc $v\to x$ with $x<v$, the definition of the order gives $d_S(x)\ge d_S(v)$. By the weighted outdegree identity \eqref{eq:score-difference}, with neighborhoods taken in $T[S]$, we have
\begin{equation}\label{eq:fast-score-difference}
 w(C_{T[S]}(vx))\ge
 w(N^+(v)\cap N^-(x))+\frac{w_x+w_v}{2} \enspace .
\end{equation}
If $X\subseteq N_B^-(v)$, then $v$ dominates $X$. Choose $x\in X$ maximizing $w(N_{T[X]}^-(x))+w_x/2$. By~\eqref{eq:weighted-average}, this maximum is at least $w(X)/2$.
All nodes of $N_{T[X]}^-(x)$ belong to $N^+(v)\cap N^-(x)$. Thus \eqref{eq:fast-score-difference} proves the assertion.

If $X\subseteq N_B^+(v)$, then every node of $X$ dominates $v$. For the backward arc $x\to v$ with $v<x$, the corresponding inequality is
\begin{equation*}
 w(C_{T[S]}(xv))\ge
 w(N^+(x)\cap N^-(v))+\frac{w_x+w_v}{2} \enspace .
\end{equation*}

Choose $x$ maximizing $w(N_{T[X]}^+(x))+w_x/2$, which is at least $w(X)/2$ by the same averaging argument with out-neighborhoods. Since $N_{T[X]}^+(x)\subseteq N^+(x)\cap N^-(v)$, this also proves the assertion.
\end{proof}

\subsection{The selection algorithm}

\begin{lemma}\label{lem:fast-select}
Let $y\in[0,1]^d$ be rational. Suppose that $S\subseteq V$ consists of positive-weight nodes with $s_v\ge t>0$ for all $v\in S$, where $t$ is rational, and that $\mathcal P$ is a family of pairs with disjoint endpoints, admissible for $S$. Let $z=t+\sum_{e\in\mathcal P}y_e$. There is a deterministic algorithm that returns either a cut or an ordered sequence of blocks in $S$ whose union has weight at least $f(z)w(S)$.

The algorithm runs in time polynomial in $n$ and the encoding lengths of $y$, $t$, and the weights. It uses only node and pair variables.
\end{lemma}

\begin{proof}
We proceed by induction on $|S|$. If $S=\emptyset$, return the empty sequence. Test \eqref{eq:triple} and~\eqref{eq:pair}, and test \eqref{eq:anchor} and~\eqref{eq:gain} for the current family. Unless a cut is returned, \eqref{eq:pair-lower} holds throughout $S$. If $z\ge\delta$, the whole set $S$ is a block, so return this single block. Otherwise let $j$ be the level of $z$, and write
\begin{equation*}
 f_j=\frac1{g_j}=f(z) \enspace .
\end{equation*}

Construct the score order and the backward graph $B$ as in \cref{subsec:fast-geometry}. If $B$ has no edges, return the sequence of all singleton blocks in this order. Otherwise, use the intervals $J_0,J_1$ and $L$ defined there.

First test whether $w_v\ge3f_jL$ for some node $v\in J_1$. If so, the singleton block \mbox{$H=\{v\}$} satisfies \eqref{eq:fast-payment} by \cref{lem:fast-interval-bounds}(i). Select the two exterior sequences recursively and concatenate them with $H$ as described after \eqref{eq:fast-payment}.

For each $v\in J_1$, consider separately its earlier and later backward neighbors in $J_1$. Within either of these sets $X$, put
\begin{equation*}
 X_0=\{x\in X:y_{vx}<1/6\}
 \qquad\text{and}\qquad X_1=X\setminus X_0 \enspace .
\end{equation*}

As in the candidate test in the proof of \cref{lem:select}, \eqref{eq:triple} gives $y_{xx'}>1/6$ for distinct $x,x'\in X_0$. Thus $X_0$, if nonempty, is a block. If $w(X_0)\ge3f_jL$, use it as $H$ in \eqref{eq:fast-payment}, which holds by \cref{lem:fast-interval-bounds}(ii).

If $X_1\ne\emptyset$, apply \cref{lem:fast-score-completion} to $X_1$ and $v$ to find $x\in X_1$ such that, for $H=C_{T[S]}(\{v,x\})$,
\begin{equation*}
 w(H)\ge w(X_1)/2 \enspace .
\end{equation*}

Test \eqref{eq:anchor} and~\eqref{eq:gain} for the single pair $\{v,x\}$, which is admissible for $H$. As in the completion candidate test of \cref{lem:select}, we have $y_{ab}\ge y_{vx}+y_a+y_b-1>1/6$ for distinct $a,b\in H$, so~$H$ is a block unless a cut was returned. If $w(H)\ge5f_jL$, it satisfies \eqref{eq:fast-payment} by \cref{lem:fast-interval-bounds}(iii), and we use it in the same way.

If a test succeeds, we make the two exterior calls and return the resulting sequence. Suppose that none of the tests succeeds. For every $v\in J_1$, the singleton has weight less than $3f_jL$. For each of its two sets $X$ of backward neighbors in $J_1$, we have $w(X_0)<3f_jL$ and $w(X_1)<10f_jL$. In particular, for every $v\in J_1$,
\begin{equation}\label{eq:fast-small}
 \begin{split}
 w_v&<3f_jL,\\
 w(N_B^-(v)\cap J_1)&<13f_jL,\\
 \text{and}\qquad w(N_B^+(v)\cap J_1)&<13f_jL \enspace.
 \end{split}
\end{equation}
The strict bounds hold also for empty neighbor sets.

Let
\begin{equation*}
 D_0=(N_B(u_0)\cup N_B(v_0))\cap J_0 \enspace .
\end{equation*}

Since $u_0$ is the first node and $v_0$ the last node of $J_0$, only later neighbors of $u_0$ and earlier neighbors of $v_0$ occur in this union. Therefore \eqref{eq:fast-small} implies
\begin{equation}\label{eq:fast-D0}
 w(D_0)<26f_jL \enspace .
\end{equation}
Both endpoints $u_0,v_0$ belong to $D_0$. Every node of $J_0\setminus D_0$ forms a directed triangle with $u_0,v_0$: it lies strictly between them and is not a backward neighbor of either.

We now distinguish two ranges of levels.

\medskip
\noindent\textit{The first five levels}.

Suppose $0\le j<5$. Put $S'=J_0\setminus D_0$ and $\mathcal P'=\mathcal P\cup\{\{u_0,v_0\}\}$. By \eqref{eq:fast-recurrence} and~\eqref{eq:fast-D0}, set~$S'$ has positive weight. Moreover, $\mathcal P'$ has disjoint endpoints and is admissible for $S'$. Use the recursive procedure on $S'$ with $\mathcal P'$ and the same $t$. Its parameter $z'$ satisfies $z'\ge2z$ by \eqref{eq:amplify}. Thus, by \eqref{eq:fast-level-shifts}, the procedure either returns a cut or gives ordered blocks whose union~$H$ has weight
\begin{equation*}
 w(H)\ge \frac{w(S')}{g_{j-1}}>
 \frac{(1-26f_j)L}{g_{j-1}}=3f_jL \enspace .
\end{equation*}
In the equality we used $g_j=3g_{j-1}+26$. As $H\subseteq J_0$, \cref{lem:fast-interval-bounds}(iv) gives $w(K(H))\le3L$. We therefore have \eqref{eq:fast-payment}, and complete this case by selecting the two exterior sequences. The recursive call on $S'$ is on a proper subset since $D_0$ contains both endpoints of the chosen edge.

\medskip
\noindent\textit{The boundary matching procedure}.

Suppose now that $j\ge5$ and that \eqref{eq:fast-small} and~\eqref{eq:fast-D0} hold. Set
\begin{equation}\label{eq:fast-theta}
 \theta=\frac{5g_{j-5}}{2g_j} \enspace .
\end{equation}
In particular $0<\theta<1$. We first consider the boundary at the beginning of $J_0$. Let~$\mathcal E$ be the set of backward edges with an earlier endpoint strictly before $J_0$ and a later endpoint in $J_0$. Their endpoints belong to $J_1$. For any such edge $xy$, with $x<y$, put
\begin{equation*}
 D(x,y)=(N_B^+(x)\cap J_1)\cup(N_B^-(y)\cap J_1) \enspace.
\end{equation*}
This set contains both endpoints of the edge, and by \eqref{eq:fast-small},
\begin{equation}\label{eq:fast-edge-cost}
 w(D(x,y))<26f_jL \enspace .
\end{equation}

Construct a sequence of edges from $\mathcal E$ as follows. Initially no node is forbidden. Repeatedly choose an edge $xy$ with neither endpoint forbidden, choosing the one with its endpoint in $J_0$ farthest to the right. Break ties in a fixed order. Add $xy$ to the sequence and forbid all nodes of $D(x,y)$. Stop after $q$ choices or when no further edge can be chosen.

Let $\mathcal M$ denote the resulting sequence, viewed also as a set of pairs when its order is not needed. It has disjoint endpoints. For distinct selected edges $xy$ and $x'y'$, all earlier endpoints lie before $J_0$ and all later endpoints in $J_0$. Neither $xy'$ nor $x'y$ is an edge of~$B$: this follows from the forbidding rule at the time the earlier selected edge was chosen. Thus in $T$ there is a directed cycle
\begin{equation*}
 y\to x\to y'\to x'\to y \enspace .
\end{equation*}
In particular, the pairs in $\mathcal M$ are mutually incompatible. We do not require the absence of backward edges between two earlier endpoints or between two later endpoints.

For a prefix $J$ of $J_0$, possibly empty, let $\mathcal M(J)$ be the edges of $\mathcal M$ with their later endpoints strictly after $J$, and put
\begin{equation*}
 D(J)=\bigcup_{xy\in\mathcal M(J)}D(x,y) \enspace .
\end{equation*}
The endpoints in $J_0$ of the successive chosen edges strictly decrease in the order: the sequence is chosen by decreasing priority, eligibility can only be lost, and once an edge is selected its later endpoint is forbidden. Therefore $\mathcal M(J)$ is an initial segment of the sequence $\mathcal M$.

We use two properties of this sequence.

\begin{enumerate}
 \item If $|\mathcal M(J)|<q$, then $D(J)$ contains an endpoint of every backward edge with one endpoint strictly before $J_0$ and the other in $J_0\setminus J$. Indeed, if $\mathcal M(J)$ is a proper initial segment, then the next selected edge has its later endpoint in $J$. At that step, there could not have been an eligible edge with its later endpoint in $J_0\setminus J$, since such an edge would have had higher priority. If $\mathcal M(J)=\mathcal M$, the construction stopped before reaching $q$ edges, and hence no eligible edge remained. This proves the assertion in both cases.
 \item Each node of $J\setminus D(J)$ completes a directed triangle with every pair in $\mathcal M(J)$. Indeed, for $xy\in\mathcal M(J)$ and $v\in J\setminus D(J)$, we have $x<v<y$. Neither $xv$ nor $vy$ is backward, by the definition of $D(x,y)$. Hence $x\to v\to y\to x$ is a directed triangle.
\end{enumerate}

As $J$ grows through the prefixes of $J_0$, the sets $\mathcal M(J)$ and $D(J)$ decrease by inclusion, so the weight of $J\setminus D(J)$ is nondecreasing. Choose the shortest prefix $J$ satisfying
\begin{equation}\label{eq:fast-prefix}
 w(J\setminus D(J))\ge\theta L  \enspace .
\end{equation}
Such a prefix exists: for the full interval $J_0$ the matching segment is empty and the left-hand side is $L$. The empty prefix does not satisfy \eqref{eq:fast-prefix}.

Let $J^-$ be the prefix obtained by removing the last node $v$ of $J$. By the choice of $J$, $w(J^-\setminus D(J^-))<\theta L$. Using $D(J)\subseteq D(J^-)$, \eqref{eq:fast-small} and~\eqref{eq:fast-edge-cost}, and $|\mathcal M(J^-)|\le q$, we obtain
\begin{align}
 w(J\cup D(J))
 &\le w(J^-\cup D(J^-))+w_v \notag\\
 &<(\theta+26qf_j+3f_j)L \enspace .\label{eq:fast-boundary-loss}
\end{align}
The coefficient on the right is strictly less than $1/2$. Indeed, \eqref{eq:fast-recurrence} and~\eqref{eq:fast-theta} give
\begin{equation*}
 \theta+(26q+3)f_j
 =\frac{5g_{j-5}+52q+6}{2g_j}<\frac12,
\end{equation*}
because $g_j=g_{j-1}+52q+32+5g_{j-5}$. In particular, $J$ is a proper prefix of $J_0$ of weight less than $L/2$.

There are now two possible outcomes of the procedure.

If $|\mathcal M(J)|=q$, set $S'=J\setminus D(J)$ and $\mathcal P'=\mathcal P\cup\mathcal M(J)$. By property (ii) and the incompatibility of the selected pairs, $\mathcal P'$ is admissible for $S'$ and has disjoint endpoints. Its parameter $z'$ satisfies $z'\ge(q+1)z\ge qz$. Apply the recursive procedure to $S'$ with $\mathcal P'$ and the same $t$. By \eqref{eq:fast-level-shifts} and~\eqref{eq:fast-prefix}, unless a cut is returned, it gives ordered blocks whose union~$H$ satisfies
\begin{equation*}
 w(H)\ge\frac{w(S')}{g_{j-5}}\ge
 \frac{\theta L}{g_{j-5}}=\frac52 f_j L \enspace .
\end{equation*}
Since $H\subseteq J$ and $w(J)<L/2$, \cref{lem:fast-interval-bounds}(iv) yields
\begin{equation*}
 w(K(H))\le2L+w(J)<\frac52L \enspace .
\end{equation*}
Thus \eqref{eq:fast-payment} holds, and we complete this call using the two exterior sequences. We call this a successful boundary test.

If $|\mathcal M(J)|<q$, the procedure instead returns the set $J\cup D(J)$. By property (i), after deleting this set there is no backward edge between the nodes strictly before $J_0$ and the remaining nodes of $J_0$. The weight of the deletion set satisfies \eqref{eq:fast-boundary-loss}. We call this an unsuccessful boundary test.

The test at the end of $J_0$ is obtained by reversing the order in this construction. Explicitly, consider backward edges with an earlier endpoint in $J_0$ and a later endpoint strictly after $J_0$. Prioritize the endpoint in $J_0$ farthest to the left, and for each edge $xy$ with $x<y$ forbid the same set $D(x,y)=(N_B^+(x)\cap J_1)\cup(N_B^-(y)\cap J_1)$. For a suffix $J$ retain the initial segment of chosen edges whose earlier endpoints lie strictly before $J$, and choose the shortest suffix satisfying \eqref{eq:fast-prefix}. The argument just given applies with the order and all arcs reversed: backward edges as unordered pairs, directed cycles, triangle completions, and the admissibility of families are invariant under this reversal. Hence this test either gives the successful construction or a set of weight bounded by \eqref{eq:fast-boundary-loss} whose deletion separates the remaining nodes of $J_0$ from the exterior on the right, with all arcs forward. Notice that the score order is not needed again for these two boundary tests; they use only \eqref{eq:fast-span} and~\eqref{eq:fast-small}.

\medskip
\noindent\textit{Both boundary tests are unsuccessful}.

Suppose that $j\ge5$ and none of the local or boundary tests succeeds. Let $Z$ be the union of the two deletion sets returned by the boundary tests and $D_0$. From \eqref{eq:fast-D0} and~\eqref{eq:fast-boundary-loss} we obtain
\begin{align}
 w(Z)
 &<\left(2\theta+(52q+32)f_j\right)L\notag\\
 &=\left(\frac{5g_{j-5}+1696}{g_j}\right)L
 =\left(1-\frac{g_{j-1}}{g_j}\right)L \enspace .\label{eq:fast-total-loss}
\end{align}
This bound does not require the three deletion sets to be disjoint.

Partition $S\setminus Z$ into the sets $S^-$, $S^0$, and $S^+$ of remaining nodes strictly before $J_0$, in~$J_0$, and strictly after $J_0$, respectively. By the two unsuccessful boundary tests, there is no backward edge between $S^-$ and $S^0$ or between $S^0$ and $S^+$. There is also no backward edge between $S^-$ and $S^+$, by the maximal weight of $J_0$. Consequently all arcs between these three sets point forward.

By \eqref{eq:fast-total-loss}, $S^0$ has positive weight. Since it avoids $D_0$, every node of $S^0$ completes the pair $\{u_0,v_0\}$. Recursively select ordered blocks in $S^-$ and $S^+$ with $t,\mathcal P$, and in $S^0$ with $t,\mathcal P\cup\{\{u_0,v_0\}\}$. In the middle call the parameter is at least $2z$. Thus the weight guarantee there is at least $w(S^0)/g_{j-1}$. Concatenate the three resulting sequences unless a cut is returned.

To verify the total weight, write $X=w(Z\setminus J_0)$ and $Y=w(Z\cap J_0)$, so that $w(Z)=X+Y$. Put $A=g_j/g_{j-1}>1$. The sum of the three weight guarantees is at least
\begin{equation*}
 \begin{aligned}
 f_j\big(w(S)-L-X+A(L-Y)\big)
 &\ge f_j\big(w(S)-L+A(L-X-Y)\big)\\
 &\ge f_j w(S),
 \end{aligned}
\end{equation*}
where the last inequality follows from \eqref{eq:fast-total-loss}, which says $X+Y<(1-1/A)L$. This completes the inductive proof of the weight bound.

\medskip
\noindent\textit{Run time of the selection procedure}.

At each call, all the operations before recursion, including testing the inequalities, computing the score order, finding the maximum-weight backward interval, testing the neighborhoods, and constructing the two matching sequences and their prefixes or suffixes, take polynomial time. We recompute the order within each new subset using the original weights.

The sets passed to the recursive calls are disjoint proper subsets of the current set. In a successful local test, at least one node belongs to the selected block and is not passed to either exterior call. In the first-five-level case or a successful boundary test, the call within~$J_0$ is on a proper subset of $J_0$, and the exterior calls exclude $J_0$. When both boundary tests fail, both endpoints of the longest backward arc are deleted and not passed to any call. Thus at least one node in each nonempty call is not passed to its children; the same node cannot be counted at another call, because child sets are disjoint. There are at most $n$ nonempty calls. Empty calls can be omitted.

The families of incompatible pairs have at most $n/2$ pairs, and are stored explicitly. Every parameter $z$ is a sum of the unchanged $t$ and at most $n/2$ pair coordinates of the original vector. Hence it has polynomial encoding length. Since $z\ge t>0$, the level~$j$ is bounded by a polynomial in the encoding length of $t$. The recurrence \eqref{eq:fast-recurrence} yields positive integers of encoding length $O(j+1)$: for example $g_j\le6g_{j-1}+1696$ for $j\ge5$. Levels are found by exact comparisons with $\delta/2^j$, and all the weight tests use rational arithmetic. The procedure therefore runs in polynomial time in the stated input length. This completes the proof.
\end{proof}

\subsection{The improved rounding algorithm}

The following estimate explains the choice of the constants in \eqref{eq:fast-recurrence} and the value of $\delta$.

\begin{lemma}\label{lem:fast-integral}
For $f$ defined by \eqref{eq:fast-function}, we have
$
 \int_0^{2\delta}\frac{dr}{f(r)}
 =\frac{7631}{15268}<\frac12.
$
\end{lemma}

\begin{proof}
Put $A_i=\sum_{j=0}^i g_j/2^{j+1}$ for $i\ge0$. The first five terms of the sequence $(g_j)$ are $29,113,365,1121,3389$. Let
\begin{equation*}
 G=\sum_{j=0}^\infty \frac{g_j}{2^{j+1}} \enspace .
\end{equation*}
To justify convergence before computing $G$, consider the partial sum $A_N$ with $N\ge5$. By~\eqref{eq:fast-recurrence},
\begin{equation*}
 \begin{aligned}
 A_N
 &=A_4+\frac12(A_{N-1}-A_3)
   +1696\sum_{j=5}^N2^{-j-1}
   +\frac5{32}A_{N-5}\\
 &\le A_4+\frac{1696}{32}
   +\left(\frac12+\frac5{32}\right)A_N \enspace .
 \end{aligned}
\end{equation*}
The coefficient of $A_N$ on the right is less than one, so these nondecreasing partial sums are bounded. Passing to the limit in the equality gives
\begin{equation*}
 G=A_4+\frac12(G-A_3)+\frac{1696}{32}+\frac5{32}G.
\end{equation*}
Equivalently,
\begin{equation*}
 \frac{11}{32}G=A_4-\frac12A_3+\frac{1696}{32}
 =\frac{7620}{32} \enspace .
\end{equation*}
Thus $G=7620/11$. The interval for level $j$ has length $\delta/2^{j+1}$ and $1/f(r)=g_j$ there. On $[\delta,2\delta]$, the function is one. Consequently
\begin{equation*}
 \int_0^{2\delta}\frac{dr}{f(r)}
 =\delta(1+G)=\frac{7631}{15268}<\frac12,
\end{equation*}
as claimed.
\end{proof}

\begin{lemma}\label{lem:fast-rounding}
Given non-negative rational weights and a rational vector $y\in[0,1]^d$, we can find either a transitive set satisfying \eqref{eq:round-target} or a cut, with the same coefficient bounds as in \cref{lem:rounding}. The algorithm takes polynomial time in $n$ and the encoding lengths of the weights and $y$, and uses at most one application of \cref{lem:exact}, with $k=695$.
\end{lemma}

\begin{proof}
We apply \cref{lem:fast-select} in place of \cref{lem:select} in the proof of \cref{lem:rounding}, using the value $\delta=1/1388$ fixed in this section. As before, test \eqref{eq:triple} and~\eqref{eq:pair}, put $U=\{v:w_v>0,\ s_v>0\}$, and partition $U$ into $E=\{v\in U:s_v\ge2\delta\}$ and $L_0=\{v\in U:0<s_v<2\delta\}$.

If $L_0=\emptyset$, take $H=\emptyset$. Otherwise put $L_r=\{v\in L_0:s_v\ge r\}$ for $r>0$ and choose~$r$ maximizing $A=f(r)w(L_r)$. Since $f$ is nondecreasing, it suffices to inspect the distinct values of $s_v$ in $L_0$, with exact rational comparisons. By \cref{lem:fast-integral},
\begin{equation*}
 \sum_{v\in L_0}w_vs_v
 =\int_0^{2\delta}w(L_r)\,dr
 \le A\int_0^{2\delta}\frac{dr}{f(r)}
 <\frac A2 \enspace .
\end{equation*}
Apply \cref{lem:fast-select} to the maximizing set $L_r$, with $t=r$ and $\mathcal P=\emptyset$. Unless a cut is returned, the union $H$ of its ordered blocks has weight at least $A$ and hence satisfies \eqref{eq:low-weight} with the present value of $\delta$. Moreover, every directed triangle of $T[H]$ lies in one block, so each of its pairs has value at least $\delta$. This is precisely the triangle-pair condition \eqref{eq:triangle-pairs}, now with $\delta=1/1388$.

The remainder of the proof of \cref{lem:rounding} applies without change: on $E\cup H$, a family of incompatible disjoint pairs has at most one pair with value below $\delta$. We can therefore use \cref{lem:exact} with
\begin{equation*}
 k=\frac1{2\delta}+1=695 \enspace .
\end{equation*}
An obstruction yields a cut of the form \eqref{eq:anchor}; otherwise the exact optimum on $E\cup H$ gives either the final weighted valid inequality or a transitive set satisfying \eqref{eq:round-target}. The stronger selection procedure still uses only the same triple, pair and admissible-family inequalities, so the coefficient and encoding-length bounds in \cref{lem:rounding} are unchanged.

The selection takes polynomial time by \cref{lem:fast-select}, and the only application of the dynamic program is with $k=695$.
\end{proof}

Using \cref{lem:fast-rounding} in place of \cref{lem:rounding} in the algorithm of \cref{sec:algorithm} preserves the approximation guarantee and LP certificate. We now bound its run time.

\subsection{An explicit run-time bound}\label{subsec:explicit-time}

Let $L_w$ denote the total binary encoding length of the original rational weights. After scaling, put $\beta=1+\lceil\log_2(W+1)\rceil+\lceil\log_2(n+1)\rceil$, which is polynomially bounded in $L_w$. In the estimates below, factors polynomial in $\beta$ are kept separate from powers of $n$.

\begin{lemma}\label{lem:central-cuts}
Consider the ellipsoid method in dimension $p\ge2$, starting from a ball of integer radius $R\ge1$ about the origin. Suppose the nonzero integer normals of the central cuts have entries of absolute value at most $H_0\ge1$, and at most $N$ updates are made. Put
\begin{equation*}
b_0=N+\lceil\log_2(R+1)\rceil+\lceil\log_2(H_0+1)\rceil+\lceil\log_2(p+1)\rceil \enspace .
\end{equation*}
There are rational central-cut updates which preserve containment of the retained half, reduce the volume by a factor at most $\exp(-1/(4p))$ in each update, and take $O(p^2+b_0)$ arithmetic operations per update on numbers with $O(b_0)$ bits.
\end{lemma}

\begin{proof}
Write the current ellipsoid as $\mathcal E(c,A)=\{x:(x-c)^{\mathsf T}A^{-1}(x-c)\le1\}$, where $A$ is symmetric positive definite. The exact central-cut update, with $u=Aa$ and $\sigma=a^{\mathsf T}Aa$, is
\begin{equation*}
 \widehat c=c-\frac{u}{(p+1)\sqrt{\sigma}}
 \qquad\text{and}\qquad
 \widehat A=\frac{p^2}{p^2-1}\left(A-\frac{2uu^{\mathsf T}}{(p+1)\sigma}\right) \enspace .
\end{equation*}
After transforming the old ellipsoid to the unit ball and the retained half to $x_1\le0$, the new center is $-e_1/(p+1)$ and the shape has diagonal entries $p^2/(p+1)^2,p^2/(p^2-1),\ldots,\linebreak p^2/(p^2-1)$. For a retained point with $x_1=t\in[-1,0]$, its squared norm in the new ellipsoid is at most $1+2(p+1)(t^2+t)/p^2\le1$. The relative eigenvalues give $(4/9)A\preceq\widehat A\preceq(4/3)A$, where $\preceq$ denotes the positive semidefinite order. The exact volume ratio is
\begin{equation*}
 \frac p{p+1}\left(\frac p{\sqrt{p^2-1}}\right)^{p-1}
 \le \exp\left(-\frac1{2(p+1)}\right),
\end{equation*}
by $\log(1+x)\ge x/(1+x)$ and $-\log(1-x)\le x/(1-x)$ in their respective domains.

Use the fixed grid $\rho=2^{-2N-20}/p^4$ and $\epsilon_0=1/(100p^2)$. Round $\widehat A$ symmetrically to the grid, obtaining $A_0$, and approximate and round $\widehat c$ to the grid with coordinatewise error at most $\rho$, obtaining $c'$. Take $B_0=A_0+p\rho I_p$ and $A'=(1+\epsilon_0)^2B_0$. By induction the shapes after $j$ updates satisfy
\begin{equation*}
 R^2(4/9)^jI_p\preceq A\preceq R^2 2^jI_p \enspace .
\end{equation*}
Indeed, $\lambda_{\min}(\widehat A)\ge2^{-2N}$ and the spectral norm of the matrix rounding error is at most~$p\rho$, so
$\widehat A\preceq B_0\preceq(1+\epsilon_0)\widehat A$.
The center error has $B_0^{-1}$-norm at most $\sqrt p\,\rho\,2^N\le\epsilon_0$; the triangle inequality gives $\mathcal E(\widehat c,\widehat A)\subseteq\mathcal E(c',A')$. Also $(4/9)A\preceq A'\preceq(1+\epsilon_0)^3(4/3)A\preceq2A$, completing the induction. The volume ratio is at most
\begin{equation*}
 \exp\left(-\frac1{2(p+1)}+\frac{3}{200p}\right)
 \le \exp\left(-\frac1{4p}\right) \enspace .
\end{equation*}

The stored shapes have a common denominator determined by $\rho(1+\epsilon_0)^2$ and entries of absolute value at most $R^22^N$. Center coordinates have denominator $1/\rho$ and absolute value at most $N(R2^{N/2}+1)$, by the bound $\|Aa\|_2/\sqrt{\sigma}\le\sqrt{\lambda_{\max}(A)}$. All stored entries and intermediate matrix-update numbers have $O(b_0)$ bits, using the common denominator for the matrix-vector product and the scalar $\sigma$. Since $\sigma\ge2^{-2N}$, rational bisection on $[0,2^N]$ finds an approximation to $1/\sqrt{\sigma}$ within $\rho/(4\max\{1,\|u\|_\infty\})$ in $O(b_0)$ steps. Rounding the resulting center to the grid achieves the required error. Thus an update requires $O(p^2+b_0)$ arithmetic operations on $O(b_0)$-bit numbers. \end{proof}

In the estimates below, we allow cubic bit cost for each arithmetic operation.

\begin{lemma}\label{lem:query-cost}
In the algorithm of \cref{sec:algorithm}, there are $O(n^4\beta)$ ellipsoid updates. The total cost of the updates and the rounding procedures, excluding the exact dynamic programs, is $O(n^{22}\beta^5)$ bit operations, for either selection algorithm.
\end{lemma}

\begin{proof}
In \cref{sec:algorithm}, $p=d=O(n^2)$, $R=d$, and $H_0=W$. Since $\log(1/\nu)=O(d\beta)$, the count \eqref{eq:iteration-count} gives $N=O(n^4\beta)$ and $b_0=O(n^4\beta)$. The total bit cost of the updates is $O(n^{20}\beta^5)$.

At each rounding query, there are at most $n$ nonempty selection calls in either version of the proof. In a call, all set operations, inequality tests, graph and order constructions, and matching scans can be performed by enumerating vertices, pairs and triples. For example, there are at most $O(n^2)$ candidate completion sets, each requiring at most $O(n^2)$ gain tests, and at most $n/2$ matching choices. The family sum in an inequality is computed once for the current family. A bound of $O(n^5)$ elementary operations per call, apart from the selection-function computation, suffices. The common grid denominator of the query is also a denominator for $t$ and $z$. In the faster selection procedure, the level $j$ of a positive $z$ is therefore $O(b_0)$, and computing the level and the required recurrence values takes $O(b_0)$ arithmetic operations on $O(b_0)$-bit numbers. All other rational comparisons, including the squared comparisons in the simpler selector, use numbers of $O(b_0+\beta)$ bits. The initial threshold search tests at most $n$ values, with the same bounds per test. Hence the total non-DP cost of rounding at one center is bounded by $O(n^{18}\beta^4)$ using cubic bit-cost arithmetic. Over all centers this is $O(n^{22}\beta^5)$.

\end{proof}

\begin{lemma}\label{lem:certificate-cost}
The final LP in \cref{sec:algorithm}, including the computation of an optimal dual vector, can be solved in $O(n^{80})$ time times a polynomial in $\beta$.
\end{lemma}

\begin{proof}
 If $P=\{y:Ay\le b\}$ has $m$ rows, then $m=O(n^4\beta)$ and the integral coefficients and right-hand sides have absolute value at most $W$. By strong duality, the system
 \begin{equation*}
 Ay\le b,\qquad \pi\ge0,\qquad A^{\mathsf T}\pi=c
 \qquad\text{and}\qquad c^{\mathsf T}y=b^{\mathsf T}\pi
 \end{equation*}
is feasible and any solution gives the required optimal primal and dual vectors. It has $p=d+m=O(n^4\beta)$ variables and $O(p)$ inequalities after replacing equalities by opposite inequalities. All its variables are non-negative, since $P$ includes the coordinate box. For this system, it suffices to prove a coarse polynomial bound. We use the method of Aspvall and Stone~\cite[Lemma~6]{AS80} to obtain an exact feasible point.

More generally, let a feasible system $Dx\le e$ in $p$ variables include nonnegativity and have $O(p)$ rows with integer data bounded by $H_0\ge1$. It has a vertex (minimize the sum of its non-negative coordinates and take a vertex of the resulting bounded optimal face). By Cramer's rule its coordinates are bounded in absolute value by $Q=p!H_0^p$. Set $\tau=1/(4(p+1)Q)$ and consider $Dx\le e+\tau\mathbf1$. This relaxed system contains a ball of radius $r_0=\tau/(2pH_0)$ about the vertex, inside the ball of integer radius $R=2pQ+2$ about the origin. Run rational central cuts, testing all relaxed rows, with volume tolerance $(r_0/p)^p$. The contained ball has larger volume, so a feasible center must be found. By the bounds just proved, this takes $O(p^3\log(pH_0+1))$ updates with the same order of bit precision, because $\log Q=O(p\log(pH_0+1))$.

To recover an exact feasible point, write $\theta_i(x)=D_i x-e_i$ for the residual of row $i$. Starting at the feasible relaxed center, let $I$ be the rows with non-negative residuals. If their normals do not span all row normals, choose an integer direction $v$ orthogonal to the normals in $I$ and with positive scalar product with some other row normal; such a direction of coordinate magnitude at most $Q$ is obtained by solving the corresponding independent equations and clearing a determinant denominator. Move in direction $v$ until the first previously negative residual reaches zero. The non-negative residuals are unchanged and the others remain nonpositive; the rank of the span of $I$ increases. Thus at most $p$ such steps suffice. At the resulting point $x$, choose independent rows from $I$ spanning all normals, and solve their equations $D_i z=e_i$, setting free coordinates to zero. If $\Delta>0$ is the absolute determinant of the chosen nonsingular minor, then $\Delta z$ is integral. Every row normal is a linear combination of the chosen rows with coefficients $D'_i/\Delta$, where $|D'_i|,\Delta\le Q$. Consequently, for every row $j$,
\begin{equation*}
 \Delta(D_jz-e_j)
 =\Delta\theta_j(x)-\sum_i D'_i\theta_i(x)
 \le (p+1)Q\tau<1 \enspace .
\end{equation*}
The left side is integral, so $z$ satisfies the original system.

During recovery the common denominator of the current point is multiplied in each step by an integer at most $pH_0Q$, and, writing $M$ for the old maximum coordinate magnitude, the new magnitude is at most $M+QH_0(1+pM)\le(1+pH_0Q)(1+M)$. Thus the bit lengths stay $O(p^3\log(pH_0+1))$. All required directions, independent rows and solutions can be computed by exact Gaussian elimination (or fraction-free elimination) and row scans, using at most $O(p^6)$ arithmetic operations over the recovery steps, with the same bit-length bound. This follows, for instance, by computing bases and nonsingular minors from scratch in each step; the intermediate elimination entries are ratios of minors. Including the rational ellipsoid updates and row tests, a bound of $O(p^{16}(\log(pH_0+1))^5)$ bit operations suffices. For the primal-dual system above, $H_0=W$ and $p=O(n^4\beta)$, so even $O(n^{80})$ times a polynomial in $\beta$ is a valid bound for the final LP solve and the other non-DP operations.
\end{proof}

\begin{theorem}\label{thm:improved-time}
The algorithm of \cref{thm:polynomial}, with the rounding algorithm of \cref{lem:fast-rounding}, is a deterministic $2$-approximation for \DFVS{} in tournaments with non-negative rational node weights. It constructs the LP relaxation satisfying \eqref{eq:certificate}, and its run time is $O(n^{701})$.
\end{theorem}

\begin{proof}
The approximation guarantee and the LP certificate follow from the proof of \cref{thm:polynomial}, since \cref{lem:fast-rounding} has the same two outcomes and coefficient bounds as \cref{lem:rounding}. By \cref{lem:query-cost}, the number of rounding calls is $O(n^4\beta)$. Each uses at most one application of \cref{lem:exact} with $k=695$. The dynamic program depends only on the tournament, the selected node set and the scaled integer weights, not on the precision of the ellipsoid query. Hence its run time per call is $O(n^{697})$ times a polynomial in $\beta$. The total run time of the dynamic programs is thus $O(n^{701})$ times a polynomial in $\beta$. All other work is bounded by \cref{lem:query-cost,lem:certificate-cost} and takes at most $O(n^{80})$ times a polynomial in $\beta$. Since $\beta$ is polynomially bounded in $L_w$, this gives the stated run time.
\end{proof}

This completes the proof of \cref{thm:main}.

\paragraph{Use of AI.}
The authors worked on this problem for the past two years,
gradually developing new ideas that led to the $9/4$-approximation
and subsequently to the $(2+\varepsilon)$-approximation.
The ideas developed in these earlier works are essential to the
present work. AI helped to further develop these ideas,
accelerate the research process, and complete the proof of the
$2$-approximation. In particular, GPT-6.2 contributed to improving the run time
of the algorithm.

\end{document}